%% file: paper_release.tex
\PassOptionsToPackage{table}{xcolor}

\documentclass[letterpaper]{article} 
\usepackage{aaai2027}               
\usepackage[hyphens]{url}           
\usepackage{graphicx}               
\usepackage{natbib}                 
\usepackage{caption}                
\usepackage{amsmath}
\usepackage{amssymb}

\usepackage{xcolor}
\usepackage{booktabs}
\usepackage{multirow}
\usepackage{array}
\usepackage{tabularx}
\usepackage{ragged2e}
\usepackage{siunitx}
\usepackage{arydshln}

\usepackage{algorithm}
\usepackage{algpseudocode}

\usepackage{enumitem}
\usepackage{bibentry}
\usepackage{newfloat}
\usepackage{listings}

\definecolor{headergray}{RGB}{245,245,245}
\definecolor{rowgray}{RGB}{240,240,240}
\definecolor{lightgray}{gray}{0.95}

\definecolor{impgreen}{RGB}{0,100,0}
\definecolor{mutedred}{RGB}{176,60,60}
\definecolor{gainred}{RGB}{176,60,60}
\definecolor{dashgray}{RGB}{150,150,150}

\newcommand{\gainval}[1]{\textbf{+#1}}

\newcommand{\drop}[1]{\textsubscript{$\downarrow$#1}}
\newcommand{\maxdrop}[1]{\textsubscript{\textbf{$\downarrow$#1}}}

\newcolumntype{Y}{>{\centering\arraybackslash}X}

\DeclareCaptionStyle{ruled}{
  labelfont=normalfont,
  labelsep=colon,
  strut=off
}

\floatstyle{ruled}
\newfloat{listing}{tb}{lst}{}
\floatname{listing}{Listing}

\title{
AdLoop: An Agentic Feedback Loop for
Domain-Specific LLMs Post-Training in
Local-Life Service Advertising
}

\author{
    Long Zhang\textsuperscript{\rm 1},
    Mengting Li\textsuperscript{\rm 1},
    Hao Jiang\textsuperscript{\rm 1}\corresponding,
    Sheng Yu\textsuperscript{\rm 1},
    Fei Pan\textsuperscript{\rm 1},
    Peng Jiang\textsuperscript{\rm 1}
}

\affiliations{
    \textsuperscript{\rm 1}Kuaishou Technology, Beijing, China\\
    zhanglong11@kuaishou.com,
    jianghao11@kuaishou.com
}

\begin{document}

\maketitle

\begin{abstract}
\vspace{-0.1cm}
LLMs are increasingly deployed in specialized domains where reliable decisions depend on domain knowledge, business semantics, and domain-specific rules. However, general LLMs are mainly trained on general-domain corpora and often lack such knowledge, limiting reliability when applied to specialized domains such as local-life advertising.
Adapting LLMs to such domains typically requires substantial manual effort to construct supervision, diagnose errors, and revise training data. Recent work automates individual stages, including supervised data synthesis and weakness discovery. Yet these efforts remain stage-specific and fall short of an end-to-end
agentic feedback loop that derives both supervision and diagnostics from
raw business signals, localizes semantic weaknesses behind model failures, and reconstructs training data accordingly. 
To address this gap, we propose \textbf{AdLoop}, an agentic feedback loop for post-training domain-specific LLMs in local-life advertising.
AdLoop coordinates four role-specialized agents to construct field-aligned supervision from raw business signals, build diagnostic evaluations, map
model errors to business-semantic fields, and reconstruct fresh supervision across feedback rounds. 
The Ad Understanding Card (Ad Card) provides the shared semantic interface that aligns supervision construction, diagnostic evaluation, and subsequent reconstruction. \textbf{Card-Chain Learning
(CCL)} uses the Ad Card as intermediate supervision to help the model learn field-structured semantics.
From real-world local-life ads, we construct an instance-disjoint
feedback validation set and \textbf{LocalAds-Bench}, a final
test set, and evaluate 30 LLMs under a unified protocol. 
On LocalAds-Bench, AdLoop improves Qwen3-8B by 9.61-pp. Under the same protocol, it achieves higher accuracy than
open-source 70B-class baselines such as Llama-3.1-70B, and also exceeds proprietary models including GPT-5 and Kimi-K2.6. AdLoop also preserves general capabilities, with an average decrease of
only 0.44-pp relative to the base model across five general-capability benchmarks.
\end{abstract}
\vspace{-0.1cm}


\section{Introduction}

\begin{figure}[t]
  \centering  
\includegraphics[width=1.02\linewidth,height=0.6\textheight,keepaspectratio]{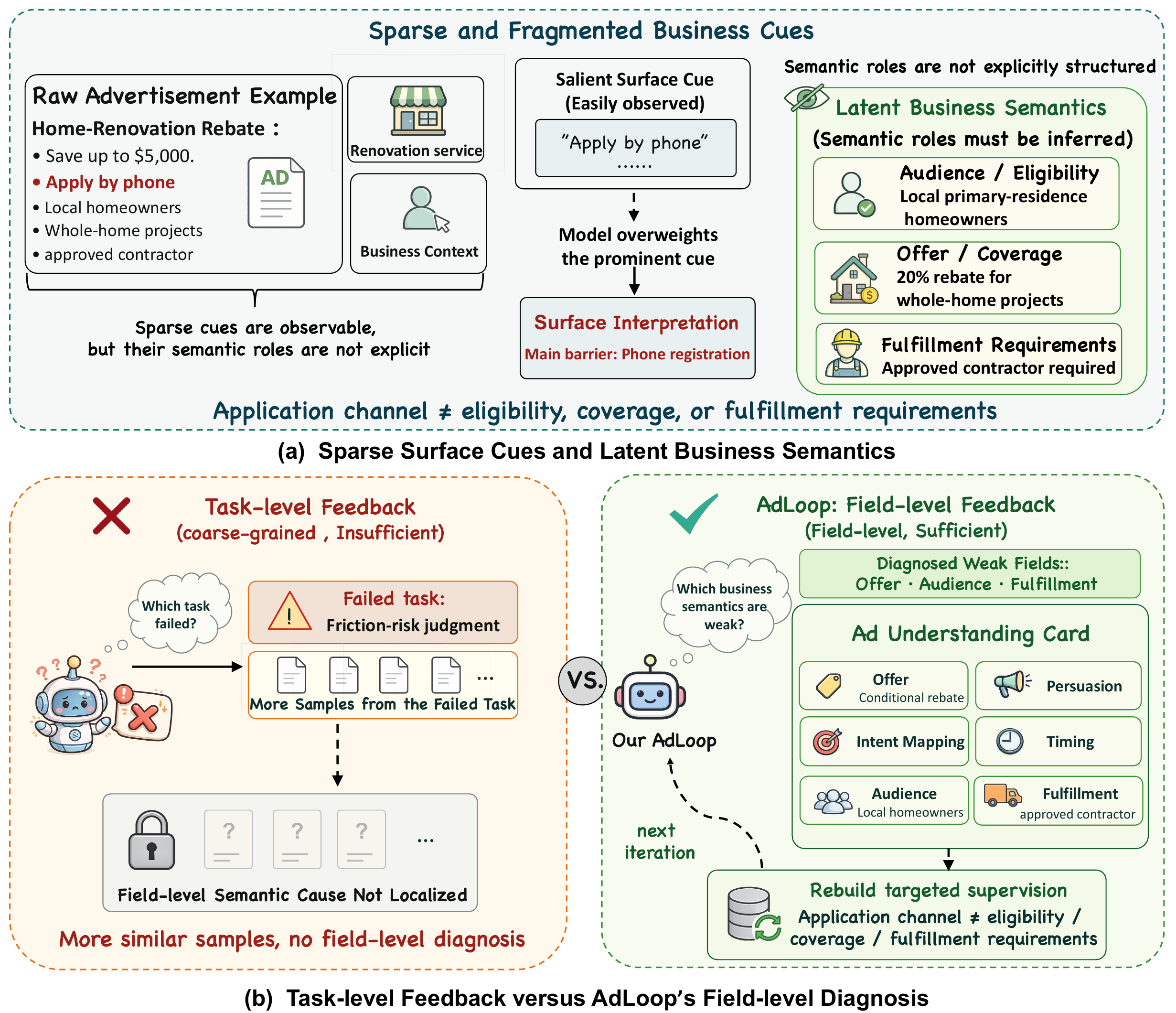}
  \vspace{-0.6cm}
  \caption{Comparison between coarse task-level feedback and AdLoop's field-level semantic feedback.}
  \label{fig:intro}
  \vspace{-0.5cm}
\end{figure} 
 
Large language models (LLMs) have demonstrated strong general
capabilities~\cite{wang2025episodic,zhang2025enhancing}. However, these
capabilities do not automatically yield reliable decisions in specialized
domains, where accurate interpretation often depends on domain-specific
concepts, constraints, and rules.
Prior work in chip
design~\cite{liu2023chipnemo}, finance~\cite{wu2023bloomberggpt}, and
medicine~\cite{singhal2023large} shows that domain-specific post-training
can help LLMs acquire such knowledge when it is underrepresented in
general-domain pretraining corpora~\cite{gururangan2020don}.
Local-life
advertising is a representative setting~\cite{jiang2026rest,cheng2024adapting,zhang2026interpretable}: Short ad copy often conveys implicit business semantics, including when an ad should be served, whom it targets, and how the advertised service must be fulfilled~\cite{gao2026your,liu2025real}.
Figure~\ref{fig:intro}(a) illustrates a typical failure mode in this setting. 
In a renovation-rebate ad, a model may treat the salient cue ``apply by
phone'' as the main conversion barrier, although it only specifies the
entry channel. The actual constraints---homeowner eligibility, whole-home
renovation, and use of an approved contractor---determine the eligible
audience, covered service scope, and redemption path, thereby governing
whether the offer can be fulfilled.

Adapting LLMs to such domains typically requires substantial manual effort to construct supervision, design diagnostic evaluations, analyze errors, and revise training data~\cite{zhang2025video}. Recent work has reduced this cost by automating individual stages, including supervised data
synthesis~\cite{mitra2024agentinstruct,nayak2024learning}, feedback-driven training-data optimization~\cite{khan2025dataenvgym,li2025montessori}, and model weakness discovery~\cite{cheng2024autodetect}. LocalGPT
further shows the potential of multi-agent systems for constructing instruction data in local-life services~\cite{lan2025benchmarking}. 
Yet these efforts remain stage-specific and fall short of an end-to-end agentic feedback loop that derives supervision and diagnostics from raw business signals, diagnoses model failures at the granularity of business-semantic fields, and reconstructs supervision accordingly. 
Closing this gap requires addressing four linked questions:
(Q1) how to construct supervision from raw business signals,
(Q2) how to build diagnostic evaluations,
(Q3) how to map model failures to business-semantic fields, and
(Q4) how to translate these diagnostics into supervision for the next round.

Existing work does not address these questions jointly, leaving two key
gaps. First, current supervision-synthesis
methods~\cite{mitra2024agentinstruct,lan2025benchmarking} typically
follow a one-shot data generation process, so evaluation results cannot
readily feed back into business-semantic diagnosis or supervision reconstruction.
Second, although feedback-driven
methods~\cite{khan2025dataenvgym} can update training data based on model
performance, they usually rely on predefined training sets, evaluation
sets, and task spaces.
As a result, they cannot jointly derive training supervision and diagnostic dimensions from raw business signals~\cite{rao2025apt}. 
Their diagnostic units are also often defined by task-level error types
or free-form capability descriptions, making it difficult to identify the
specific business semantics that a model lacks. For the renovation-rebate example in Figure~\ref{fig:intro}(b), coarse
task-level feedback may only indicate a failure in conversion-friction
judgment or suggest adding more risk-related renovation examples. 
In contrast, field-level semantic feedback can reveal more specific
gaps, such as homeowner eligibility, whole-home renovation scope,
approved-contractor requirements, and the distinction between an
application channel and a fulfillment constraint. These diagnosed gaps can then guide targeted supervision reconstruction
in the next round.

To address these gaps, we propose \textbf{AdLoop}, an end-to-end agentic feedback loop that closes the adaptation cycle from raw advertisement (ad) signals to failure-driven supervision reconstruction. 
AdLoop coordinates four specialized agents with separated roles to address
these questions (\textbf{Q1--Q4}). The Instruction Agent extracts an \textbf{Ad Understanding Card (Ad Card)} from
each ad and its business context and constructs field-aligned
supervision. 
The Benchmark Agent constructs a feedback validation set and a held-out final test set.
The Evaluation Agent maps model errors to Ad Card fields and aggregates
them across question types. Based on the resulting field-level scores and error patterns, the Training Agent reconstructs the fresh supervision for the next round.

At the core of AdLoop is the Ad Card, a
shared interface for business semantics across agents and tasks. It connects supervision construction, diagnostic evaluation design, field-level error aggregation, and training-data reconstruction within a common semantic space. Thus, task failures can be mapped to field-level semantic gaps that guide
subsequent supervision reconstruction.
To help the target model internalize these structured semantics, we further introduce
\textbf{Card-Chain Learning (CCL)}. 
CCL uses the Ad Card as training-time output-side intermediate
supervision, encouraging the target model to learn field-structured
semantics without requiring an externally supplied Card at inference. 
On LocalAds-Bench, AdLoop improves Qwen3-8B accuracy from 60.24\% to 69.85\%, an absolute gain of 9.61
percentage points. It also outperforms the 32B LLM used to instantiate its agents,
70B-class baselines such as Llama-3.1-70B and Llama-3.3-70B, and many
proprietary models, including GPT-5 and Kimi-K2.6, under the same
protocol. AdLoop also preserves general capabilities, with an average decrease of
only 0.44 percentage points (pp) relative to the base model across five general-capability
benchmarks.

Our contributions are summarized as follows:
\vspace{-0.1cm}
\begin{itemize}
\item We introduce \textbf{AdLoop}, an end-to-end agentic post training loop that connects supervision construction, diagnostic evaluation, field-level weakness diagnosis, and subsequent supervision reconstruction from raw ad signals.

\item We design the \textbf{Ad Card} as a shared interface for business semantics across agents and tasks, and introduce
\textbf{CCL} to incorporate field-structured Ad
Card semantics into target-model training.

\item We construct an instance-disjoint feedback validation set and
\textbf{LocalAds-Bench}, a final test set, and provide a systematic evaluation of 30 LLMs under a unified protocol.

\end{itemize}

\section{Related Work}
\subsection{Domain-Specific Post-Training of LLMs}

Adapting LLMs to specialized domains is commonly achieved through continued training on domain corpora and instruction tuning for downstream tasks~\cite{gururangan2020don}. Prior work in finance~\cite{wu2023bloomberggpt}, law~\cite{colombo2024saullm}, chip design~\cite{liu2023chipnemo},  medicine~\cite{singhal2023large}, code~\cite{roziere2023code}, and e-commerce~\cite{li2024ecomgpt,herold2025domain} shows that domain data can supplement knowledge underrepresented in pretraining and improve performance on specialized tasks. These studies establish the importance of domain-specific post-training, but they primarily focus on injecting domain knowledge through curated corpora, training recipes, and task-specific supervision. In contrast, our work studies how domain data can be organized into an iterative post-training process in which model failures are diagnosed along business-semantic dimensions and used to guide subsequent supervision updates.

\subsection{Agentic Post-Training and Feedback Loops}
Early studies primarily used large language models to automate supervision construction or iterative data augmentation~\cite{khan2025dataenvgym}. AgentInstruct~\cite{mitra2024agentinstruct} formulates the use of strong models to generate post-training data for target models as generative teaching, employing agentic flows to automatically produce prompts and responses from raw data sources. S3~\cite{wang2023let} and LLM2LLM~\cite{lee2024llm2llm} further leverage student-model errors to iteratively synthesize targeted training data and improve the target model through subsequent fine-tuning.
More recent work has expanded beyond data generation toward broader agentic post-training systems and benchmarks~\cite{rank2026posttrainbench}. LaMDAgent~\cite{yano2025lamdagent} uses task-level feedback to search over post-training actions, data and model choices, hyperparameter configurations, and execution order. FT-Dojo~\cite{li2026ft} develops an evaluation-driven framework for autonomous fine-tuning that jointly refines data and training strategies. Pioneer Agent~\cite{atreja2026pioneer} focuses on continual adaptation of small language models, supporting data acquisition, validation and regression-set construction, iterative training, and failure-driven refinement in both cold-start and production settings.
However, existing methods largely rely on task-level feedback or free-form failure descriptions, and lack a shared domain-semantic representation that consistently connects
supervision construction, diagnosis, and reconstruction.
In contrast, AdLoop uses the Ad Card as a unified business-semantic space, enabling field-level feedback to drive supervision reconstruction and CCL.

\begin{figure*}[tp]
  \centering
  \includegraphics[width=0.98\linewidth]{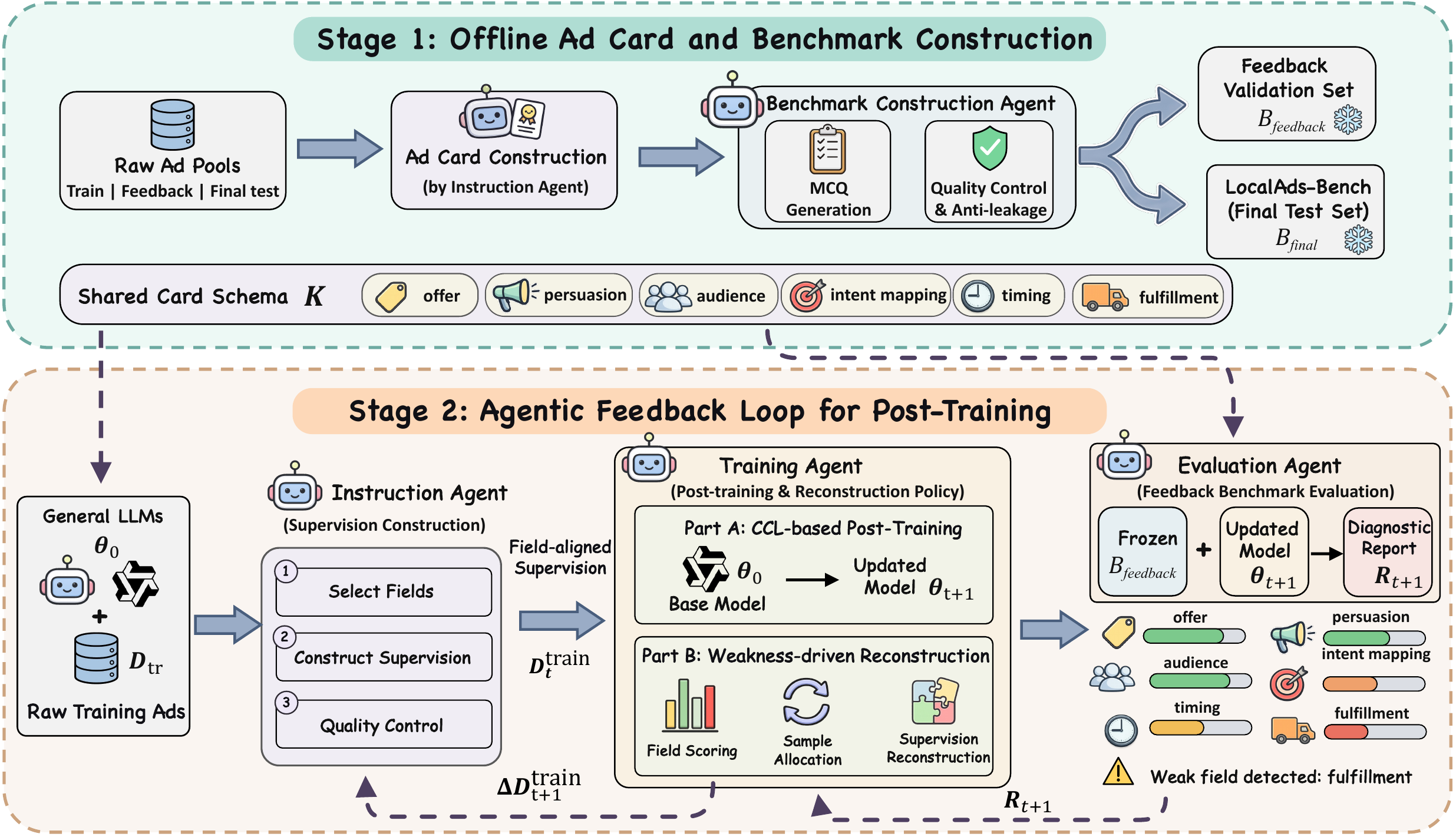}
  \vspace{-0.2cm}
  \caption{Overview of AdLoop: four role-separated agents construct the Ad Cards
and benchmarks from raw ads, diagnose weak business-semantic fields, and iteratively
reconstruct training supervision.}
  \label{f4}
  \vspace{-0.6cm}
\end{figure*}

\section{Methodology}
\label{sec:method}

\subsection{Overview}
\label{sec:method_overview}
We propose \textbf{AdLoop}, an agentic feedback loop for post-training
LLMs in local-life advertising. Let
$\mathcal{D}^{\mathrm{raw}}_{\mathrm{tr}}$ denote the raw training corpus,
and let $\mathcal{D}^{\mathrm{raw}}_{\mathrm{feedback}}$ and
$\mathcal{D}^{\mathrm{raw}}_{\mathrm{final}}$ denote two evaluation pools
that are disjoint from the training corpus and from each other. Given a
base model $\theta_0$ to be adapted, we refer to the model being
post-trained by AdLoop as the \textit{target model}. At each feedback
round, AdLoop initializes and post-trains a model from $\theta_0$,
diagnoses its weaknesses in understanding field-specific business
semantics, and reconstructs the training set accordingly. The best model
selected across rounds is returned as the adapted target model
$\theta^{*}$.

AdLoop defines a shared field schema
$\mathcal{K}=\{s_k\}_{k=1}^{K}$ for supervision construction, benchmark
construction, error diagnosis, and data reconstruction. In local-life
advertising, the schema contains six fields:
\textit{offer}, \textit{persuasion}, \textit{audience},
\textit{intent\_mapping}, \textit{timing}, and
\textit{fulfillment}. For an advertisement $a$, we define its Ad Understanding Card
(\textbf{Ad Card}) as
$c(a)=\{c^{(k)}(a)\}_{s_k\in\mathcal{K}}$, where
$c^{(k)}(a)$ captures the business semantics associated with field
$s_k$. The Ad Card instantiates the schema for each ad and serves
as a field-structured interface across agents and tasks.

AdLoop has two stages. In \textbf{Stage 1: Offline Ad Card and Benchmark
Construction}, the Instruction Agent induces, validates, and freezes
$\mathcal{K}$, and constructs frozen Card collections for the training,
feedback, and final test pools. With this schema, the Benchmark
Agent constructs two separate evaluation sets: a feedback validation set
$\mathcal{B}_{\mathrm{feedback}}$ and a final test set
$\mathcal{B}_{\mathrm{final}}$. 
In \textbf{Stage 2: Agentic Feedback Loop for Post-Training}, the agents
iteratively perform fresh supervision construction, model post-training,
diagnosis on the feedback validation set, and weakness-driven training-set
reconstruction. Across rounds, only the training set is reconstructed.
The base model $\theta_0$, the field schema, the Card collections, and $\mathcal{B}_{\mathrm{feedback}}$ and 
$\mathcal{B}_{\mathrm{final}}$ remain fixed.

\subsection{Feedback Validation Set and LocalAds-Bench}
\label{sec:benchmark}

The Benchmark Agent constructs the feedback validation set and final test set independently from their corresponding ad pools and frozen Cards. For
$z\in\{\mathrm{feedback},\mathrm{final}\}$, let
$\mathcal{B}_{z}=\{\xi_j\}_{j=1}^{M_z}$, where
\vspace{-0.2cm}
\begin{equation}
\xi_j=(a_j,q_j,\mathcal{O}_j,y_j,\kappa_j,\tau_j).
\label{eq:benchmark_item}
\end{equation}
Here $a_j$ is the input ad, $q_j$ is the question, $\mathcal{O}_j$ is the
candidate set, $y_j$ is the correct answer, $\tau_j$ is the task type, and
$\kappa_j\in\mathcal{K}$ denotes the primary Card field whose semantics
are tested by question $j$. Each question is assigned one primary
diagnostic field, and both score aggregation and error attribution are
performed according to $\kappa_j$.


Task types and Card fields have a many-to-many relationship: a task type
may cover multiple primary Card fields, and a Card field may be tested
through multiple task types. Task types define the evaluation form, whereas
Card fields define the business semantics being diagnosed.

Both sets follow the same construction and quality-control pipeline, but are built from disjoint advertisement pools and audited separately. 
The Benchmark Agent first filters low-information and near-duplicate ads
and enforces instance-level separation across the three pools.
It then generates questions grounded in specific Card fields
and constructs plausible semantic distractors from related ads and
model-generated candidates. Each item is checked for whether it targets
one identifiable Card field, in addition to ambiguity, answer leakage,
option artifacts, position and length biases, and answerability without
the ad. Items that do not admit a clear field-level diagnosis are revised
or removed. Revised items are screened again, and automated checks, model-based review, and human spot checks are used to filter ambiguous answers, leakage, option artifacts, and field mismatches. Further construction details and quality statistics are reported
in the supplementary material.

During the feedback loop, only $\mathcal{B}_{\mathrm{feedback}}$ is available to the Evaluation Agent,
where it is used for field-level diagnosis, checkpoint selection, and
stopping. In contrast, $\mathcal{B}_{\mathrm{final}}$ remains sealed
throughout the loop and is used only once, after all models and experimental settings have been fixed, to evaluate the prespecified
target models and baselines. We refer to the held-out final test set $\mathcal{B}_{\mathrm{final}}$
as LocalAds-Bench and report all main results on it.

\subsection{AdLoop: Agentic Feedback Loop}
\label{sec:feedback_loop}

The feedback loop coordinates the Instruction, Training, and Evaluation
Agents through the Ad Card interface, with $\mathcal{B}_{\mathrm{feedback}}$ serving as the validation set for diagnosis.

\textbf{Instruction Agent.}
\label{sec:instruction_agent}
The Instruction Agent turns raw training ads and their frozen Cards into
field-aligned supervision. At feedback round $t$, it builds a fixed-size
training set
$\mathcal{D}^{\mathrm{train}}_t
=\bigcup_{k=1}^{K}\mathcal{D}^{(k)}_t$ with
$|\mathcal{D}^{\mathrm{train}}_t|=N$, where
$\mathcal{D}^{(k)}_t$ contains examples associated with field $s_k$.
The agent constructs three types of supervision: attribute supervision
for explicit properties, reasoning supervision for implicit semantics
such as decision makers and fulfillment risks, and contrastive
supervision for ads with similar surface forms but different business
meanings. Each example retains its source field and quality status. Across
feedback rounds, the same construction and quality-control pipeline is
used, while the allocation of examples across fields is updated.

\textbf{Training Agent.}
\label{sec:training_agent}
The Training Agent has two roles. First, at feedback round $t$, it
initializes a model from $\theta_0$ and post-trains it on
$\mathcal{D}^{\mathrm{train}}_t$ for $E$ epochs, yielding
$\theta_{t+1}=\operatorname{Train}(\theta_0,
\mathcal{D}^{\mathrm{train}}_t,E)$. In all experiments, $E=3$, and
checkpoint selection uses only
$\mathcal{B}_{\mathrm{feedback}}$. In the full AdLoop model,
$\operatorname{Train}(\cdot)$ is implemented with Card-Chain Learning.
Second, after receiving $\mathcal{R}_{t+1}$, the Training Agent converts
field-level weakness signals into a reconstruction policy
$\rho_{t+1}$, which determines supervision priorities and guides
next-round training-data reconstruction.

\textbf{Evaluation Agent.}
\label{sec:evaluation_agent}
Let $\hat{y}_{t+1,j}$ be the prediction of $\theta_{t+1}$ on question $j$, and let
$\mathcal{Q}_k=\{j\mid\kappa_j=s_k\}$ collect questions whose primary
diagnostic field is $s_k$. The corresponding field accuracy is
\vspace{-0.35cm}
\begin{equation}
d_{t+1}^{(k)}=\frac{1}{|\mathcal{Q}_k|}
\sum_{j\in\mathcal{Q}_k}\mathbb{I}[\hat{y}_{t+1,j}=y_j].
\label{eq:field_accuracy}
\vspace{-0.2cm}
\end{equation}
The Evaluation Agent releases only a field-level diagnostic report over
the Ad Card fields:
\vspace{-0.1cm}
\begin{equation}
\mathcal{R}_{t+1}
=
\{(s_k,r_{t+1}^{(k)})\}_{k=1}^{K},
\qquad
r_{t+1}^{(k)}=1-d_{t+1}^{(k)}.
\label{eq:diagnostic_report}
\vspace{-0.11cm}
\end{equation}
Here $r_{t+1}^{(k)}$ is the field-level weakness score, computed as the
error rate over feedback questions assigned to field $s_k$. A higher
score indicates that the model struggles more with the business semantics
represented by that Ad Card field. Since $\mathcal{R}_{t+1}$ contains
only field names and aggregate scores, without ad content, question text,
options, predictions, or answers, it can guide next-round supervision
allocation without exposing any individual benchmark item.

\textbf{Loop Update.}
\label{sec:loop_update}
Let $Z_{t+1}=\sum_{\ell=1}^{K}r_{t+1}^{(\ell)}$. When
$Z_{t+1}>0$, the Training Agent converts the weakness scores into target
numbers of regenerated examples for each field:
\vspace{-0.05cm}
\begin{equation}
\widetilde{n}_{t+1}^{(k)}
=
N
\frac{r_{t+1}^{(k)}}{Z_{t+1}}.
\label{eq:field_allocation}
\vspace{-0.1cm}
\end{equation}
An integer-allocation operator $\Pi_N$ applies rounding and preset
per-field bounds so that the final allocation sums to $N$:
\vspace{-0.4cm}
\begin{equation}
\mathbf{n}_{t+1}
=
\Pi_N(\widetilde{\mathbf{n}}_{t+1}),
\qquad
\sum_{k=1}^{K} n_{t+1}^{(k)}=N.
\label{eq:allocation_constraint}
\vspace{-0.15cm}
\end{equation}
If $Z_{t+1}=0$, the previous allocation is retained. Otherwise, the
Instruction Agent rebuilds $n_{t+1}^{(k)}$ examples for each field from
only the raw training corpus and frozen Cards, using the same
quality-controlled attribute, reasoning, and contrastive supervision
construction process.

Algorithm~\ref{alg:adloop} summarizes one run of the feedback loop. The
selection statistic $S_t$ is used only for model selection and stopping;
training-set reconstruction is driven by the field-level diagnostic
report $\mathcal{R}_t$.

\begin{algorithm}[t]
\caption{AdLoop Feedback Iteration}
\label{alg:adloop}
\footnotesize
\begin{algorithmic}[1]
\Require $\mathcal{D}^{\mathrm{raw}}_{\mathrm{tr}}$,
$\mathcal{C}^{*}_{\mathrm{tr}}$, $\mathcal{K}$,
$\mathcal{B}_{\mathrm{feedback}}$, $\theta_0$, $N$, $E$, $T$
\Ensure Selected model $\theta^{*}$

\State $\mathcal{D}^{\mathrm{train}}_0
\gets \Call{Build}{\mathcal{D}^{\mathrm{raw}}_{\mathrm{tr}},
\mathcal{C}^{*}_{\mathrm{tr}},\mathcal{K},N}$
\For{$t=0,\ldots,T-1$}
    \State $\theta_{t+1}
    \gets \Call{Train}{\theta_0,\mathcal{D}^{\mathrm{train}}_t,E}$
    \State $(\mathcal{R}_{t+1},S_{t+1})
    \gets \Call{Evaluate}{\theta_{t+1},
    \mathcal{B}_{\mathrm{feedback}},\mathcal{K}}$
    \State $\theta^{*}
    \gets \Call{Best}{\theta_{1:t+1},S_{1:t+1}}$
    \State \textbf{if} $t=T-1$ \textbf{or}
    $\Call{NoImprove}{S_{1:t+1}}$ \textbf{then break}
    \State $\mathbf{n}_{t+1}
    \gets \Call{Allocate}{\mathcal{R}_{t+1},N}$
    \State $\mathcal{D}^{\mathrm{train}}_{t+1}
    \gets \Call{Rebuild}{\mathcal{D}^{\mathrm{raw}}_{\mathrm{tr}},
    \mathcal{C}^{*}_{\mathrm{tr}},\mathcal{K},\mathbf{n}_{t+1}}$
\EndFor
\State \Return $\theta^{*}$
\end{algorithmic}
\end{algorithm}

\subsection{Field-Level Attribution and Card-Chain Learning}
\label{sec:internalization}
The feedback loop is enabled by two complementary mechanisms. The Ad Card
serves as a shared semantic interface across supervision, diagnosis, and
reconstruction, enabling model errors to be attributed to business-semantic
fields and guiding targeted supervision reconstruction. Card-Chain Learning
(CCL) further uses the Ad Card as an intermediate training target, helping
the model learn field-structured business semantics before predicting the
final answer.

\textbf{Ad Understanding Card (Ad Card).}
\label{sec:card}
For an ad $a$, $c^{(k)}(a)$ denotes the interpretation associated with
field $s_k$. The six fields describe what is offered, why the offer is
persuasive, who the target user or actual decision maker is, which user
intent the ad matches, when the ad should be served, and how the service
is fulfilled, including potential friction or risk. Each Card abstracts
the ad and its associated merchant/service information into a
field-structured representation used for supervision construction, error
attribution, and feedback-driven data reconstruction. 
For each pool $z\in\{\mathrm{tr},\mathrm{feedback},\mathrm{final}\}$, the
frozen Card collection is
$\mathcal{C}^{*}_{z}=\{c(a)\mid a\in\mathcal{D}^{\mathrm{raw}}_{z}\}$.

Card construction follows three constraints. \textbf{Evidence grounding}
requires each interpretation to be supported by the ad or associated
merchant/service evidence. \textbf{Schema consistency} keeps field
definitions and semantic granularity uniform across examples.
\textbf{Confidence awareness} prevents uncertain interpretations from
being treated as high-confidence supervision. Together, these constraints make the Card a
shared field representation for attribution and reconstruction, rather
than a relabeling of task categories. Applying AdLoop to another domain
requires inducing and validating a domain-appropriate field schema.

\textbf{Card-Chain Learning (CCL).}
\label{sec:ccl}
Field-level reconstruction identifies which business-semantic fields
receive additional supervision. 
During supervised fine-tuning, CCL introduces the Ad Card as an explicit
intermediate supervision target. 
For each training example, we construct a CCL input $x^{\mathrm{ccl}}$
from the advertisement $a$ and task instruction $q$. Neither the Ad Card
$c(a)$ nor the answer $y$ is included in the input. Conditioned on $x^{\mathrm{ccl}}$, the model generates Ad Card $c(a)$ before the final answer $y$, following the chain
$x^{\mathrm{ccl}}\rightarrow c(a)\rightarrow y$.

Let $c_{1:|c|}$ and $y_{1:|y|}$ denote the token sequences of the
serialized Ad Card and final answer, respectively. CCL computes a token-normalized next-token prediction loss for each supervised output segment:
\vspace{-0.25cm}
\begin{align}
\mathcal{L}_{\mathrm{card}}
&=
-\frac{1}{|c|}
\sum_{m=1}^{|c|}
\log P_{\theta}(c_m\mid x^{\mathrm{ccl}},c_{<m}), \label{eq:card_loss}\\
\vspace{-0.1cm}
\mathcal{L}_{\mathrm{answer}}
&=
-\frac{1}{|y|}
\sum_{n=1}^{|y|}
\log P_{\theta}(y_n\mid x^{\mathrm{ccl}},c_{1:|c|},y_{<n}).
\label{eq:answer_loss}
\vspace{-0.4cm}
\end{align}
Let $\mathbb{E}_t$ denote expectation over
$(x^{\mathrm{ccl}},c(a),y)\sim\mathcal{D}^{\mathrm{train}}_t$. The CCL objective at
iteration $t$ is
\vspace{-0.1cm}
\begin{equation}
\mathcal{L}^{(t)}_{\mathrm{CCL}}(\theta)
=
\mathbb{E}_t
\left[
\mathcal{L}_{\mathrm{card}}
+
\lambda\mathcal{L}_{\mathrm{answer}}
\right].
\label{eq:ccl_objective}
\vspace{-0.1cm}
\end{equation}
All tokens in $x^{\mathrm{ccl}}$ are label-masked and excluded from the
loss. The two losses are computed only over their respective output
segments. Segment-wise token normalization prevents the longer Ad Card segment from
receiving greater weight solely because of its length, leaving $\lambda$
to control the relative weight of answer supervision. At inference time, the model receives only the advertisement and task
instruction, and is prompted to return only the final answer. 

\begin{table*}[t]
\centering
\small
\setlength{\tabcolsep}{6.6pt}
\renewcommand{\arraystretch}{1.0}
\begin{tabular}{
ll
*{5}{S[table-format=2.2]}
S[table-format=2.0]
}
\toprule
\rowcolor{headergray}
\textbf{Type}
& \textbf{Model}
& \multicolumn{1}{c}{\textbf{Perception}}
& \multicolumn{1}{c}{\textbf{Reasoning}}
& \multicolumn{1}{c}{\textbf{Fulfill.\ \& Timing}}
& \multicolumn{1}{c}{\textbf{Risk}}
& \multicolumn{1}{c}{\textbf{Overall}}
& \multicolumn{1}{c}{\textbf{Rank}} \\
\midrule

\multirow[c]{9}{*}{\textbf{Proprietary}}
& Claude-Haiku-4.5
& 71.60 & 69.20 & 74.00 & 58.30 & 69.55 & 5 \\

& DeepSeek-V4-Flash
& 73.70 & 67.60 & 71.90 & 53.40 & 68.25 & 10 \\

& GLM-5-Turbo
& { 75.60} & 73.00 & 71.50 & 50.20 & 69.55 & 5 \\

& GPT-4o
& 64.30 & 67.60 & 74.90 & 55.80 & 66.98 & 13 \\

& GPT-5
& 70.20 & 68.90 & 70.20 & \textbf{66.80} & 68.35 & 9 \\

& Kimi-K2.6
& {\bfseries 76.30} & {\bfseries 77.80} & 71.30 & 46.80 & 68.99 & 8 \\

& MiMo-V2.5-Pro
& 66.30 & 66.50 & 67.40 & {62.30} & 65.94 & 16 \\

& Qwen3-Max
& 72.20 & 74.40 & {\bfseries 78.80} & 50.90
& {\bfseries 70.76} & {\bfseries 1} \\

& Qwen3.5-Plus
& 75.80 & 72.10 & 73.10 & 49.80 & 69.24 & 7 \\

\midrule

\multirow[c]{19}{*}{\textbf{Open-Source}}
& DeepSeek-67B
& 61.13 & 62.92 & 70.10 & 49.84 & 62.47 & 19 \\

& Gemma-2-9B-IT
& 56.38 & 63.37 & 69.27 & 58.75 & 62.53 & 18 \\

& GLM-4-9B-Chat
& 56.58 & 60.45 & 66.69 & 54.22 & 60.36 & 21 \\

& InternLM2.5-7B
& 54.96 & 64.72 & 65.70 & 44.06 & 58.10 & 24 \\

& Llama-3.1-70B
& 66.16 & {\bfseries 71.24} & {\bfseries 76.50}
& 60.94 & 69.63 & 4 \\

& Llama-3.1-8B
& 54.35 & 57.30 & 65.28 & 44.69 & 56.88 & 25 \\

& Llama-3.2-3B
& 51.16 & 57.98 & 57.81 & 42.19 & 52.78 & 28 \\


& Llama-3.3-70B
& 64.98 & 66.97 & 75.99 & 56.41 & 67.62 & 11 \\

& Mistral-7B
& 46.33 & 50.57 & 56.55 & 42.50 & 49.91 & 29 \\

& Mixtral-8$\times$7B
& 49.85 & 56.21 & 67.03 & 41.63 & 55.42 & 26 \\

& Phi-4-14B
& 67.71 & 67.64 & 68.44 & 49.22 & 64.36 & 17 \\

& Qwen2.5-72B
& {\bfseries 70.24} & 69.21 & 75.42
& {\bfseries 67.66} & {\bfseries 71.50} & 2 \\

& Qwen3-32B
& 63.87 & 64.04 & 73.84 & 60.78 & 66.95 & 14 \\

& Qwen3-14B
& 59.92 & 61.57 & 70.18 & 49.22 & 61.82 & 20 \\
\rowcolor{headergray} \cellcolor{white}
& Qwen3-8B (Base)
& 59.41 & 63.37 & 65.37 & 49.69 & 60.24 & 22 \\

& Qwen3-4B
& 53.95 & 58.20 & 63.20 & 48.28 & 58.34 & 23 \\

& Qwen3-1.7B
& 50.00 & 52.81 & 60.55 & 48.13 & 53.89 & 27 \\

& Qwen3-0.6B
& 35.63 & 37.98 & 40.53 & 41.41 & 38.88 & 30 \\

\midrule

& AdLoop-LoRA
& 64.19 & 64.28 & 73.63 & 58.75 & 66.10 & 15 \\

& AdLoop-SFT
& 62.56 & 65.74 & 73.54 & 64.06 & 67.01 & 12 \\

\rowcolor{headergray} \cellcolor{white} \multirow[c]{4}{*} & {AdLoop (Full)}
& {\bfseries 67.60}
& {\bfseries 66.67}
& {\bfseries 76.56}
& \multicolumn{1}{c}{\bfseries 70.31}
& {\bfseries 69.85}
& 3 \\

\multirow[c]{-4}{*}{\textbf{Ours (8B)}}
& {$\Delta$ vs. Base (pp)}
& \textbf{{\gainval{8.19}}}
& \textbf{{\gainval{3.30}}}
& \textbf{{\gainval{10.19}}}
& {\textbf{{\gainval{20.62}}}}
& \textbf{{\gainval{9.61}}}
& {--} \\

\bottomrule
\end{tabular}
\vspace{-0.2cm}
\caption{Performance on \textbf{LocalAds-Bench}. Bold denotes the best results within each model type. All scores are accuracies (pp).}
\label{tab:main_results}
\vspace{-0.55cm}
\end{table*}

\section{Experiments}
\label{sec:experiments}

\subsection{Experimental Setup}
\label{sec:experimental_setup}

\textbf{Research questions.}
We organize the experiments around four research questions:
\begin{itemize}
\item \textbf{RQ1:} Does AdLoop improve local-life ad understanding on
LocalAds-Bench?

\item \textbf{RQ2:} Can the Ad Card and LocalAds-Bench support reliable semantic interfaces and evaluation?

\item \textbf{RQ3:} Which components contribute to AdLoop's gains,
including field-level diagnosis over task-level diagnosis, supervision
sources, and Card-Chain Learning?

\item \textbf{RQ4:} How does AdLoop post-training affect the general
capabilities of the target model?
\end{itemize}

\textbf{Evaluation protocol.}
We use two instance-disjoint evaluation sets with distinct roles. The
feedback validation set, $\mathcal{B}_{\mathrm{feedback}}$, contains
1,920 questions and is used exclusively within the feedback loop for
field-level diagnosis, checkpoint selection, and stopping. The final test
set, $\mathcal{B}_{\mathrm{final}}$, contains 3,277 questions across 12
task types and is held out from all training and model-development
decisions. Unless otherwise noted, all LocalAds-Bench results are reported on this final test set.
All models are evaluated under the same task-only inference protocol.
Each model receives only the ad and task instruction and is
prompted to return the final answer. We apply the same answer extraction
and scoring procedure to all models. No model receives an Ad Card,
structured field annotations, or external agent outputs during inference.
For reporting, we group the 12 task types into four dimensions:
Perception (Perc.), Reasoning (Reas.), Fulfillment \& Timing (F\&T), and
Risk. We report accuracy for each dimension, while Overall denotes the
micro-averaged accuracy.

\textbf{Models and training.}
We refer to the model being post-trained as the \emph{target model};
unless stated otherwise, it is Qwen3-8B. The four agents for instruction
construction, benchmark generation, training-data reconstruction, and
evaluation are role-specialized Qwen3-32B instances independently served
via vLLM. The same agent configuration is used for all target models. Detailed post-training hyperparameters are provided in the supplementary material.


\subsection{Main Results (RQ1)}
\label{sec:main_results}

Table~\ref{tab:main_results} shows that AdLoop improves Qwen3-8B from
60.24 to 69.85 Overall, a 9.61-pp absolute gain, ranking third among
the 30 evaluated models. It also achieves the highest Risk score
(70.31), suggesting that the feedback loop is particularly useful for
risk-sensitive ad understanding. 
Under the same protocol, the resulting 8B model achieves higher accuracy than
open-source 70B-class baselines such as Llama-3.3-70B~\cite{grattafiori2024llama}, and also exceeds proprietary models including GPT-4o~\cite{achiam2023gpt} and Kimi-K2.6~\cite{team2026kimi}.
AdLoop-SFT and AdLoop-LoRA further test whether the reconstructed
supervision remains effective across adaptation settings. Both variants
use the same reconstructed supervision as AdLoop but omit Card
supervision and optimize only the answer loss; AdLoop-SFT updates all
model parameters, whereas AdLoop-LoRA updates only LoRA adapters. Both
substantially improve Qwen3-8B, with AdLoop-SFT reaching 67.01 Overall
and AdLoop-LoRA achieving a 5.86 percentage points gain.

\begin{figure}[t]
  \centering
  \includegraphics[width=1.05\columnwidth]{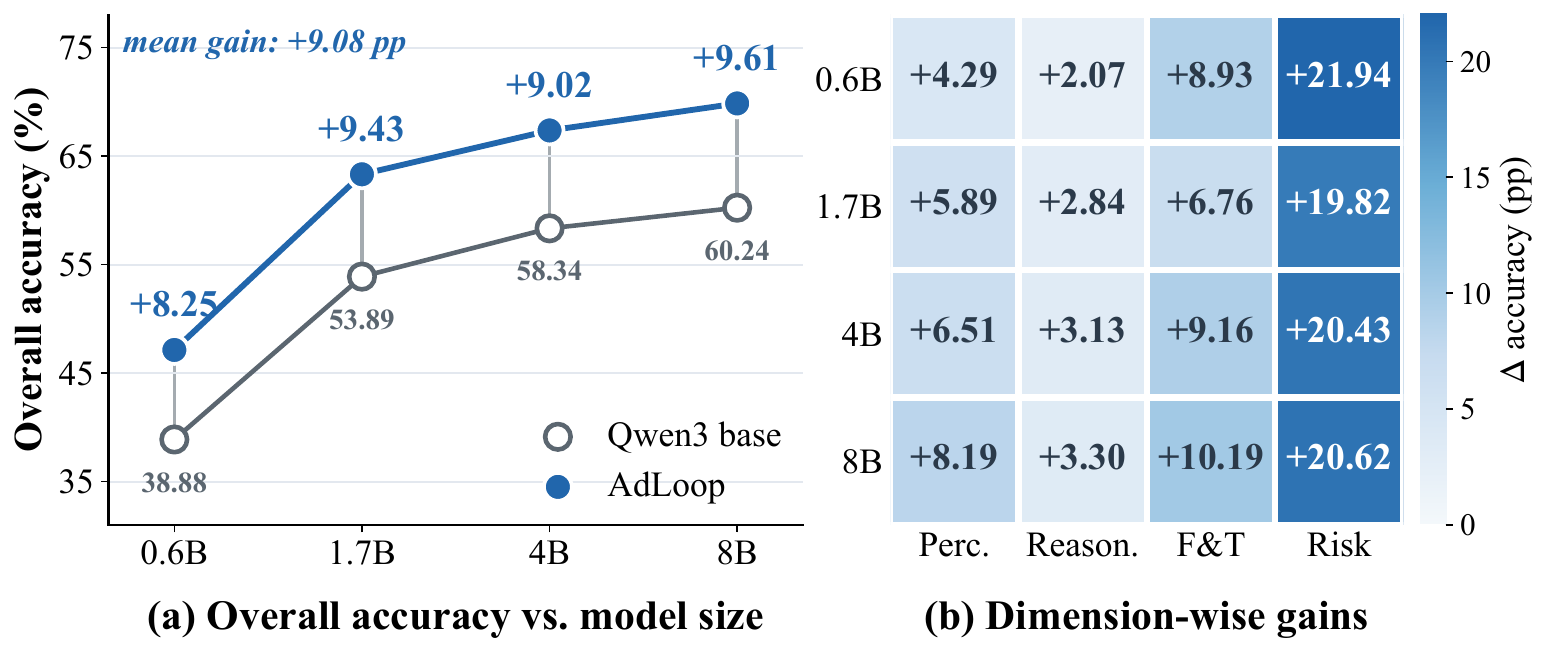}
  \vspace{-0.6cm}
  \caption{AdLoop gains across Qwen3 model scales.}
 \label{fig:scale_generalization}
 \vspace{-0.3cm}
\end{figure}

Figure~\ref{fig:scale_generalization} further shows that AdLoop
achieves higher Overall accuracy than the corresponding base model at
every Qwen3 scale from 0.6B to 8B, with gains across all four dimensions
and particularly large gains in Risk. All scales are post-trained on the
same training data---the data reconstructed by running the feedback loop
with the 8B model. With the reconstructed training data fixed, model
scale is the main factor that varies. These consistent gains suggest that
supervision reconstructed by AdLoop is transferable across model scales,
allowing smaller models to benefit without re-running the feedback loop
for each scale.

\subsection{Benchmark and Card Analysis  (RQ2)}
\label{sec:human_eval}
The 12 task types and six Ad Card fields form a many-to-many mapping: a field can be assessed through multiple task
types, and a question may require auxiliary fields beyond its primary
diagnostic field. We therefore analyze
both the Ad Card quality and the relationships among benchmark tasks.

\begin{figure}[t]
  \centering
  \includegraphics[width=1.01\columnwidth]{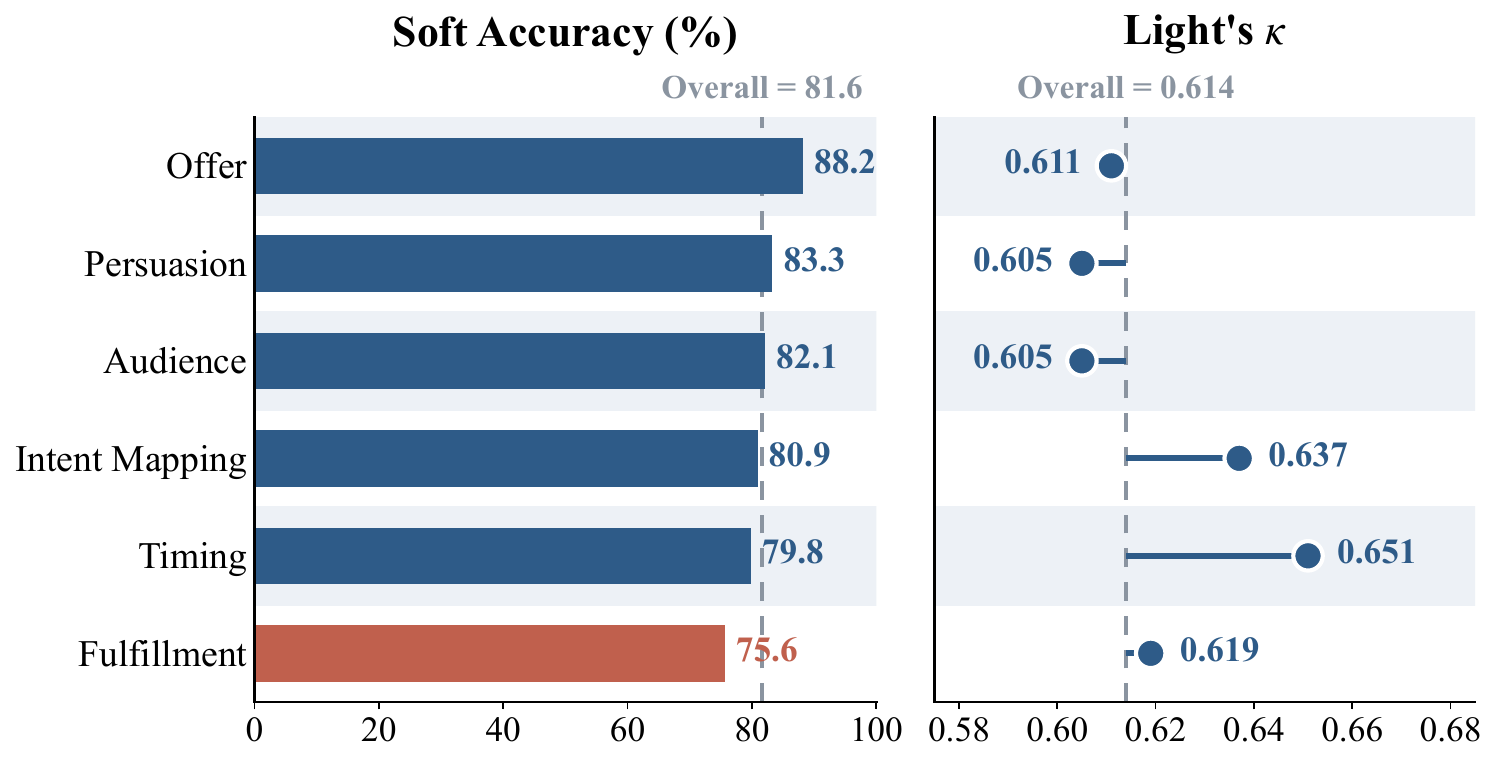}
  \vspace{-0.55cm}
  \caption{Human evaluation of Card quality.}
 \label{fig:card_quality}
 \vspace{-0.3cm}
\end{figure}

\textbf{Ad Card quality.}
Figure~\ref{fig:card_quality} reports a human evaluation of the Ad Cards. We sample 300 Card instances using a stratified protocol that covers both head and long-tail industries. Three annotators
independently rate each field as correct, partially correct, or incorrect,
and Soft Accuracy is computed by assigning scores of 1, 0.5, and 0 to
these ratings. The overall Soft Accuracy reaches 81.6\%, and Light's
$\kappa$ remains above 0.6 across fields. These results indicate that the
generated Ad Cards are reliable enough to support structured supervision and field-level diagnosis in AdLoop.

\begin{figure}[t]
  \centering
  \includegraphics[width=1.05\columnwidth]{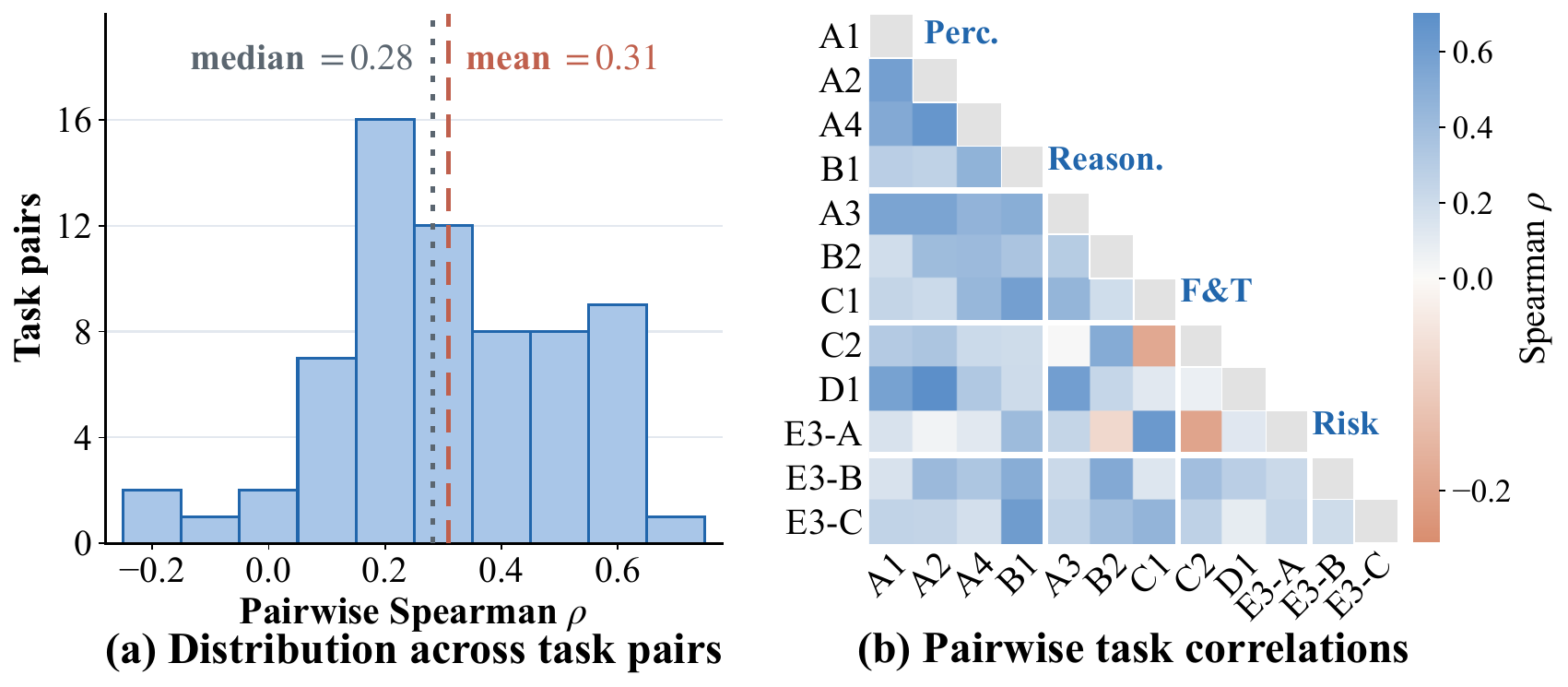}
  \vspace{-0.5cm}
  \caption{Task correlations in LocalAds-Bench.}
 \label{fig:task_correlation}
 \vspace{-0.3cm}
\end{figure}

\textbf{Task correlations.}
Figure~\ref{fig:task_correlation} reports pairwise Spearman correlations
between model rankings on the 12 LocalAds-Bench tasks, computed over the
28 external models. The correlations are mostly positive but moderate
($\bar{\rho}=0.31$, median $0.28$), suggesting that the tasks share common
ad-understanding factors while preserving substantial complementarity.
This motivates field-level diagnosis, since task-level performance alone
does not identify which business-semantic fields cause model failures.

\label{sec:feedback_granularity}

\begin{table}[!htbp]
\centering
\setlength{\tabcolsep}{3.0pt}
\renewcommand{\arraystretch}{1.08}
\resizebox{\columnwidth}{!}{
\begin{tabular}{lccccc}
\toprule
\rowcolor{headergray}
\textbf{Setting} & \textbf{Perc.} & \textbf{Reas.} & \textbf{F\&T} & \textbf{Risk} & \textbf{Overall} \\
\midrule
Qwen3-8B (Base)            & 59.41 & 63.37 & 66.37 & 49.69 & 60.24 \\
+ Attribute supervision    & 59.72 & 63.60 & 66.78 & 53.65 & 61.67 \\
+ Ad Card                  & 60.63 & 64.27 & 68.27 & 58.03 & 63.47 \\
+ Quality curation         & 60.73 & 64.72 & 69.52 & 59.22 & 64.21 \\
+ Feedback loop            & 62.25 & 65.62 & 73.09 & 63.91 & 67.01 \\
+ CCL                      & \textbf{67.60} & \textbf{66.67} &
\textbf{76.56} & \textbf{70.31} & \textbf{69.85} \\
\bottomrule
\end{tabular}
}
\vspace{-0.15cm}
\caption{Incremental ablation of AdLoop.}
\label{tab:progressive_ablation}
\vspace{0.15cm}

\centering
\footnotesize
\setlength{\tabcolsep}{1.6pt}
\renewcommand{\arraystretch}{1.20}
\begin{tabularx}{1.01\columnwidth}{
@{}
>{\raggedright\arraybackslash}p{0.24\columnwidth}
YYYYY
@{}
}
\toprule
\rowcolor{headergray}
\textbf{Setting} & \textbf{Perc.} & \textbf{Reas.} & \textbf{F\&T} & \textbf{Risk} & \textbf{Overall} \\
\midrule
Full
& \textbf{67.60}
& \textbf{66.67}
& \textbf{76.56}
& \textbf{70.31}
& \textbf{69.85} \\
\midrule

w/o Attribute
& 66.56\drop{1.04}
& 66.15\drop{0.52}
& 74.13\drop{2.43}
& 66.81\drop{3.50}
& 68.45\drop{1.40} \\

w/o Reasoning
& 64.36\maxdrop{3.24}
& 65.49\maxdrop{1.18}
& 73.06\maxdrop{3.50}
& 64.61\maxdrop{5.70}
& 67.13\maxdrop{2.72} \\

w/o Contrastive
& 66.97\drop{0.63}
& 66.37\drop{0.30}
& 74.86\drop{1.70}
& 67.42\drop{2.89}
& 68.90\drop{0.95} \\

\bottomrule
\end{tabularx}
\vspace{-0.15cm}
\caption{Instruction-Agent source ablations.}
\label{tab:source_ablation}
\vspace{-0.3cm}
\end{table}

\subsection{Ablation Studies (RQ3)}
We analyze AdLoop from three complementary perspectives: incremental
construction, diagnostic granularity, and the supervision sources used by
the Instruction Agent.

\textbf{Incremental ablation.}
Table~\ref{tab:progressive_ablation} traces the incremental construction
from the base model to full AdLoop. Each component improves performance,
raising Overall accuracy from 60.24 to 69.85. Attribute-level supervision
improves Overall from 60.24 to 61.67, and adding the Ad Card further
raises it to 63.47, suggesting that field-structured business semantics
provide useful supervision beyond plain attributes. Feedback-driven
reconstruction brings a substantial late-stage gain, improving Overall from
64.21 to 67.01 and Risk from 59.12 to 64.06, showing that field-level
diagnosis helps target weak business-semantic fields. Finally, CCL improves Overall to 69.85 and Risk to 70.31.
The 9.61-pp improvement reflects the full AdLoop rather than the field-allocation update alone.

\begin{table}[!htbp]
\centering
\footnotesize
\setlength{\tabcolsep}{1.8pt}
\renewcommand{\arraystretch}{1.10}

\begin{tabularx}{1.01\columnwidth}{@{}
>{\raggedright\arraybackslash}p{0.33\columnwidth}
YYYYY
@{}}
\toprule
\rowcolor{headergray}
\textbf{Setting} & \textbf{Perc.} & \textbf{Reas.} & \textbf{F\&T} & \textbf{Risk} & \textbf{Overall} \\
\midrule
Open-loop
& 60.05 & 63.71 & 66.64 & 55.76 & 62.89 \\

Task-level diagnosis
& 62.21 & 65.34 & 70.14 & 61.82 & 65.64 \\

\emph{Gain over open-loop}
& \gainval{2.16}
& \gainval{1.63}
& \gainval{3.50}
& \gainval{6.06}
& \gainval{2.75} \\

\arrayrulecolor{dashgray}\hdashline
\arrayrulecolor{black}

\textbf{Field-level diagnosis}
& \textbf{67.60}
& \textbf{66.67}
& \textbf{76.56}
& \textbf{70.31}
& \textbf{69.85} \\

\emph{Gain over task-level}
& \gainval{5.39}
& \gainval{1.33}
& \gainval{6.42}
& \gainval{8.49}
& \gainval{4.21} \\
\bottomrule
\end{tabularx}
\vspace{-0.15cm}
\caption{Effect of diagnostic granularity.}
\label{tab:diagnostic_granularity}

\vspace{0.15cm}

\footnotesize
\setlength{\tabcolsep}{2.2pt}
\renewcommand{\arraystretch}{1.10}
\begin{tabularx}{0.86\columnwidth}{@{}
>{\raggedright\arraybackslash}p{0.28\columnwidth}
YYY
@{}}
\toprule
\rowcolor{headergray}
\textbf{Benchmark} & \textbf{Base} & \textbf{AdLoop} & \textbf{$\Delta$ (pp)} \\
\midrule
MMLU          & 73.00 & 71.21 & $-$1.79 \\
GSM8K         & 88.40 & 87.04 & $-$1.36 \\
ARC-Challenge & 56.14 & 55.12 & $-$1.02 \\
HellaSwag     & 74.94 & 73.75 & $-$1.19 \\
\textbf{WinoGrande}    & \textbf{67.88} & \textbf{71.03} & \textbf{{\gainval{3.15}}} \\
\midrule
\textbf{Mean} & \textbf{72.07} & \textbf{71.63} & $-$0.44 \\
\bottomrule
\end{tabularx}
\vspace{-0.1cm}
\caption{General-capability retention on \mbox{Qwen3-8B}.}
\label{tab:general_capability}
\vspace{-0.2cm}
\end{table}

\textbf{Instruction-source ablations.}
Table~\ref{tab:source_ablation} isolates the three supervision sources
used by the Instruction Agent. Removing any source reduces performance
across all dimensions, indicating that attribute, reasoning, and
contrastive supervision provide complementary benefits. The largest
degradation occurs when reasoning supervision is removed, dropping
Overall from 69.85 to 67.13. This is consistent with the benchmark's
emphasis on implicit business semantics, fulfillment constraints, and
risk-sensitive interpretation.

\textbf{Diagnostic granularity.}
Table~\ref{tab:diagnostic_granularity} compares open-loop training,
task-level diagnosis, and field-level diagnosis. Task-level diagnosis
improves Overall accuracy over open-loop training, but field-level
diagnosis provides a larger additional gain, improving Overall by 4.21 and Risk by 8.49 over task-level diagnosis. This supports the central
design of AdLoop: mapping failures to
business-semantic fields provides a more informative basis for supervision
reconstruction than relying only on failed task types.

\subsection{General-Capability Retention (RQ4)}
Table~\ref{tab:general_capability} compares the original Qwen3-8B~\cite{yang2025qwen3} with
AdLoop. AdLoop incurs only a 0.44-pp average drop across five
general-capability benchmarks, while improving performance on WinoGrande.
These results suggest that the AdLoop-trained target model does not show a large aggregate degradation on the measured general-capability benchmarks.


\section{Conclusion}
We presented AdLoop, an end-to-end agentic feedback loop. AdLoop uses the Ad Card to connect supervision construction, diagnostic evaluation, field-level failure diagnosis, and diagnosis-guided reconstruction of fresh supervision, while CCL exposes structured business semantics during training. On LocalAds-Bench, the full AdLoop improves Qwen3-8B from 60.24\% to 69.85\% and reaches the best Risk score, while showing limited aggregate degradation on the five measured general-capability benchmarks. These results support the practical utility
of field-semantic feedback for domain post-training, although transfer to
new domains requires validating a new field schema and its diagnostic
reliability.
\bibliography{ref}

\clearpage
\appendix
\input{appendix_release}

\end{document}

%% file: appendix_release.tex





\section{Ad Card Construction and Validation}
\label{app:ad_card_validation}

\vspace{0.2cm}
\subsection{Ad Card Schema}
\label{app:ad_card_schema}

The Ad Card represents each advertisement with six business-semantic fields. The \textit{offer} field describes the
advertised service, offer mechanism, and conversion goal. The
\textit{persuasion} field captures selling points and benefit mechanisms.
The \textit{audience} field identifies target user groups, need states,
and decision stages. The \textit{intent\_mapping} field links the ad to
likely user intents and browsing scenarios. The \textit{timing} field
describes when the ad is helpful or interruptive. The \textit{fulfillment}
field represents the conversion path, operational constraints, friction
risks, and fulfillment risk level.

Each Card also stores provenance information and evidence spans from the
advertisement or associated business context. These evidence spans are
used during quality control to reduce unsupported field values and to keep
generated supervision grounded in the input advertisement.

\subsection{Human Evaluation Protocol for Ad Cards}
\label{app:card_human_eval}

We conduct a human evaluation to assess whether the Ad Cards generated
within AdLoop provide a reliable interface for supervision construction
and field-level diagnosis. This section describes the sampling protocol,
annotation protocol, and evaluation metrics used for the Card-quality
analysis reported in Figure~4 of the main paper.

\paragraph{Sampling protocol.}
We sample 300 Ad Cards from the full generated Card pool using a
stratified protocol. We first compute the industry distribution of all
generated Cards and select the top 20 industries by Card count. From each
head industry, we sample 10 Card instances, yielding 200 instances. To
cover long-tail industries, we then randomly select 10 industries from the
remaining industry set and sample 10 Card instances from each, yielding
another 100 instances. Within each industry, sampling is further
controlled to preserve diversity in caption length and input mode. This
procedure yields 300 Card instances for human evaluation.

\paragraph{Annotation protocol.}
Each sampled Card contains six fields: \textit{offer},
\textit{persuasion}, \textit{audience}, \textit{intent\_mapping},
\textit{timing}, and \textit{fulfillment}. Three annotators independently
evaluate each field of each Card. For each field, annotators assign one of three labels: \textit{correct}, \textit{partially correct}, or
\textit{incorrect}. 
A field is labeled as \textit{correct} if it accurately captures the
corresponding business semantics of the advertisement (ad) and its business
context, \textit{partially correct} if it captures the main semantics but
contains minor omissions or imprecise details, and \textit{incorrect} if
it is unsupported, contradictory, or fails to capture the intended semantics.

\paragraph{Soft Accuracy.}
We use Soft Accuracy as the main quality metric because partially correct
fields can still provide useful business-semantic signals for downstream
training and diagnosis. For field $k$, let
$N_{\mathrm{correct},k}$, $N_{\mathrm{partial},k}$, and
$N_{\mathrm{incorrect},k}$ denote the numbers of ratings assigned as
\textit{correct}, \textit{partially correct}, and \textit{incorrect},
respectively. These counts are aggregated over the 300 sampled Cards and
the three annotators. The total number of ratings for field $k$ is
\begin{equation}
N_{\mathrm{total},k}
=
N_{\mathrm{correct},k}
+
N_{\mathrm{partial},k}
+
N_{\mathrm{incorrect},k}.
\label{eq:card_total_count}
\end{equation}

Soft Accuracy assigns scores of $1$, $0.5$, and $0$ to
\textit{correct}, \textit{partially correct}, and \textit{incorrect}
ratings, respectively:
\begin{equation}
\text{SoftAcc}_{k}
=
\frac{
N_{\mathrm{correct},k}
+
0.5\,N_{\mathrm{partial},k}
}{
N_{\mathrm{total},k}
}.
\label{eq:card_soft_accuracy}
\end{equation}
This metric treats partially correct fields as usable but imperfect,
which better reflects the practical value of generated Cards than strict
exact-match correctness alone.

We compute Overall Soft Accuracy as the unweighted mean over the six Card
fields:
\begin{equation}
\text{Overall SoftAcc}
=
\frac{1}{6}
\sum_{k=1}^{6}
\text{SoftAcc}_{k}.
\label{eq:card_overall_soft_accuracy}
\end{equation}
The unweighted mean is used because the six fields correspond to distinct
business-semantic dimensions and are treated as equally important in the
Ad Card interface.

\paragraph{Inter-annotator agreement.}
To measure annotation reliability, we compute Cohen's $\kappa$ between
each pair of annotators. Let $\mathcal{C}=\{0,1,2\}$ denote the three
rating labels, corresponding to \textit{incorrect}, \textit{partially
correct}, and \textit{correct}. For annotators $a$ and $b$, the observed
agreement is
\begin{equation}
P_{\mathrm{observed}}^{(a,b)}
=
\frac{1}{M}
\sum_{m=1}^{M}
\mathbb{I}
\left[
y_{a,m}=y_{b,m}
\right],
\label{eq:card_observed_agreement}
\end{equation}
where $M$ is the number of evaluated items for a given field,
$y_{a,m}$ and $y_{b,m}$ are the labels assigned by annotators $a$ and $b$,
and $\mathbb{I}[\cdot]$ is the indicator function. The chance agreement is
computed from the annotators' empirical label distributions:
\begin{equation}
P_{\mathrm{chance}}^{(a,b)}
=
\sum_{c\in\mathcal{C}}
p_{a,c}\,p_{b,c},
\label{eq:card_chance_agreement}
\end{equation}
where $p_{a,c}$ and $p_{b,c}$ denote the proportions of label $c$ assigned
by annotators $a$ and $b$, respectively.

Cohen's $\kappa$ is then defined as
\begin{equation}
\kappa^{(a,b)}
=
\frac{
P_{\mathrm{observed}}^{(a,b)}
-
P_{\mathrm{chance}}^{(a,b)}
}{
1
-
P_{\mathrm{chance}}^{(a,b)}
}.
\label{eq:card_cohen_kappa}
\end{equation}

For each field $k$, we report Light's $\kappa$, defined as the average of
the three pairwise Cohen's $\kappa$ values:
\begin{equation}
\kappa_{\mathrm{Light},k}
=
\frac{1}{3}
\left(
\kappa_{1,2,k}
+
\kappa_{1,3,k}
+
\kappa_{2,3,k}
\right).
\label{eq:card_light_kappa}
\end{equation}
We also compute an overall score over all field-level ratings to summarize the stability of the annotation protocol.

\paragraph{Discussion.}
The human evaluation supports the use of Ad Cards as structured
business-semantic representations. First, the Soft Accuracy results show
that generated Card fields are generally usable for downstream
supervision and diagnosis, rather than behaving as unconstrained
free-form rationales. Second, the inter-annotator agreement indicates
that annotators can apply the field definitions and rating criteria with
reasonable consistency.

The field-level differences also provide useful diagnostic information.
Fields that are more directly grounded in ad content, such as
\textit{offer} and \textit{persuasion}, are easier to evaluate and tend to
be more reliable. Fields such as \textit{timing} and
\textit{fulfillment} require more implicit business reasoning about
temporal conditions, delivery constraints, and service feasibility. This
pattern is consistent with the motivation for field-level diagnosis:
different business-semantic fields present different levels of difficulty,
and aggregate task accuracy alone cannot reveal which semantic fields are
most challenging.

\section{Feedback and Final Evaluation Protocol}
\label{app:localads_bench}

This section details the construction protocol, task organization,
annotation procedure, and data format for the feedback validation set and
the final test set. The feedback validation set is used during AdLoop for
field-level diagnosis, checkpoint selection, and stopping. The final test
set is sealed during the feedback loop and is used only once, after all
models and experimental settings have been fixed. We refer to this final
test set as LocalAds-Bench in the main paper.

\subsection{Data Schema and Examples}
\label{app:schema_examples}

For $z\in\{\mathrm{feedback},\mathrm{final}\}$, an item in
$\mathcal{B}_z$ is represented as
\begin{equation}
\xi_j=(a_j,q_j,\mathcal{O}_j,y_j,\kappa_j,\tau_j),
\label{eq:benchmark_item_schema}
\end{equation}
where $a_j$ is the advertisement input, $q_j$ is the question,
$\mathcal{O}_j$ is a four- or five-option candidate set, $y_j$ is the
correct option, $\kappa_j$ is the Card field whose specific semantics are
tested, and $\tau_j$ is the task label. Table~\ref{tab:benchmark_schema}
gives the corresponding record-level organization. Accuracy is computed
by exact match, and Overall is the micro-average over all questions in
$\mathcal{B}_{\mathrm{final}}$.

\begin{table}[t]
\centering
\vspace{0.25em}
{\small
\setlength{\tabcolsep}{4pt}
\renewcommand{\arraystretch}{1.12}
\hyphenpenalty=10000
\exhyphenpenalty=10000
\begin{tabularx}{\columnwidth}{
@{}
>{\RaggedRight\arraybackslash}p{0.34\columnwidth}
>{\RaggedRight\arraybackslash}X
@{}}
\toprule
\textbf{Group and fields} & \textbf{Purpose} \\
\midrule

\textbf{Identity and split}\newline
{\scriptsize\textit{question\_id}, \textit{split}, \textit{creative\_identifier}}
&
Identify an item, assign it to feedback or final evaluation, and audit
instance-level separation. \\
\addlinespace[0.25em]

\textbf{Task and input}\newline
{\scriptsize\textit{task\_id}, \textit{task\_type}, \textit{caption}, \textit{ad\_metadata}}
&
Store the task definition and the advertisement text or visual--text
description together with available business context. \\
\addlinespace[0.25em]

\textbf{Answer}\newline
{\scriptsize\textit{options}, \textit{gold}}
&
Store the variable-length candidate list and exact-match target. \\
\addlinespace[0.25em]

\textbf{Diagnosis}\newline
{\scriptsize\textit{card\_field}, \textit{error\_type}}
&
Support field-level score aggregation and diagnostic analysis. \\
\addlinespace[0.25em]

\textbf{Provenance and quality}\newline
{\scriptsize\textit{source}, \textit{version}, \textit{qc\_status}}
&
Track how an item was generated and whether it was retained, revised, or
removed during construction. \\
\bottomrule
\end{tabularx}
}
\vspace{-0.2cm}
\caption{Unified record schema for the feedback validation set and final test set.}
\label{tab:benchmark_schema}
\end{table}

\begin{table*}[t]
\centering
{\small
\setlength{\fboxsep}{8pt}
\setlength{\fboxrule}{0.35pt}
\fcolorbox{black!18}{black!5}{%
\begin{minipage}{0.935\textwidth}
\textbf{Example 1: Audience inference (A4).}\\[-1pt]
\begin{itemize}\setlength{\itemsep}{1.5pt}\setlength{\parskip}{0pt}\setlength{\parsep}{0pt}\setlength{\topsep}{3pt}
  \item \textbf{Advertisement evidence:} A quiet study environment is shown together with one-to-one teacher interaction, progress monitoring by a supervising teacher, and accommodation.
  \item \textbf{Question:} Which audience is the advertisement most likely intended for?
  \item \textbf{Candidate answers:} (A) students preparing for the postgraduate entrance examination; (B) students preparing for a college English examination; (C) high-school students seeking tutoring; (D) candidates preparing for civil-service examinations.
  \item \textbf{Gold answer and field:} \textbf{A}; primary field: \textit{audience}. Accommodation, sustained supervision, and long-term study support jointly indicate an intensive postgraduate-examination program.
\end{itemize}

\vspace{2pt}\hrule\vspace{5pt}

\textbf{Example 2: Fulfillment friction (E3-C).}\\[-1pt]
\begin{itemize}\setlength{\itemsep}{1.5pt}\setlength{\parskip}{0pt}\setlength{\parsep}{0pt}\setlength{\topsep}{3pt}
  \item \textbf{Advertisement evidence:} A local subsidy program targets homeowners with an imminent need for whole-home renovation. Participation is limited to the local area, construction must be performed by a designated provider, and registration is completed by phone.
  \item \textbf{Question:} What is the main visible barrier to fulfillment?
  \item \textbf{Candidate answers:} (A) possible waiting time; (B) an in-store visit; (C) eligibility requirements; (D) a high price or long decision cycle; (E) the need for user initiation.
  \item \textbf{Gold answer and field:} \textbf{C}; primary field: \textit{fulfillment}. The location restriction, renovation requirement, and designated provider jointly create an eligibility barrier; phone registration is an action step but not the dominant fulfillment constraint.
\end{itemize}
\end{minipage}}
}
\vspace{-0.2cm}
\caption{Two representative final-test instances. The primary field is used for score aggregation; the accompanying explanation illustrates the business semantics required to select the gold answer.}
\label{tab:benchmark_examples}
\vspace{-0.4cm}
\end{table*}

\subsection{Benchmark Protocol}
\label{app:benchmark_protocol}

AdLoop uses three disjoint advertisement pools for training, feedback, and final evaluation. Separation is enforced at the advertisement-instance level using available creative identifiers. The Benchmark Agent applies
the same construction protocol independently to the feedback and final test pools, producing a 1,920-question feedback validation set,
$\mathcal{B}_{\mathrm{feedback}}$, and a 3,277-question final test set,
$\mathcal{B}_{\mathrm{final}}$. The final test set contains 12 tasks summarized into four evaluation dimensions.

The two sets serve different purposes. During feedback iterations,
$\mathcal{B}_{\mathrm{feedback}}$ is used for field-level diagnosis,
checkpoint selection, and stopping. The Training Agent receives only
field-aggregated weakness scores from this set. Advertisement content,
question text, candidate options, gold answers, item-level predictions,
and answer fragments are not included in the diagnostic report used for
training-data reconstruction. In contrast, $\mathcal{B}_{\mathrm{final}}$
remains inaccessible during training, supervision reconstruction, and stopping. After all models and configurations
have been fixed, the prespecified models are evaluated once on
$\mathcal{B}_{\mathrm{final}}$, and this evaluation provides the main
LocalAds-Bench results.

Ad Cards associated with the evaluation pools are used only to construct and annotate diagnostic questions. They are never provided to
an evaluated model. Thus, the benchmark measures inference from the
ad and task instruction rather than access to an externally supplied Ad Card.

\subsection{Agent Separation and Data Isolation}
\label{app:agent_isolation}

AdLoop uses four role-specialized agents: an Instruction Agent, a
Benchmark Agent, a Training Agent, and an Evaluation Agent. The
Instruction Agent constructs Ad Understanding Cards from raw
advertisements and associated business context. The Benchmark Agent
constructs diagnostic multiple-choice items for the feedback validation set and the final test set. 
The Training Agent post-trains the target model and converts aggregated
diagnostic reports into a field-level reconstruction policy. Following
this policy, the Instruction Agent reconstructs field-aligned supervision
from the frozen training-pool Cards.
The Evaluation Agent
evaluates target models on the feedback validation set and, after all
settings have been fixed, on the final test set.

The agents are separated by role and communicate only through persisted
artifacts, including Card files, benchmark-item files, supervision files,
and field-level diagnostic reports. Each model call is stateless and does
not receive another agent's hidden reasoning or conversation history.
During feedback iterations, the Training Agent receives only aggregated
diagnostic signals from the feedback validation set.

The final test set is isolated from the feedback loop. It is not used for
Card construction, supervision generation, training-data reconstruction,
checkpoint selection, stopping, or hyperparameter selection. After all
models and experimental settings have been fixed, the prespecified models
are evaluated once on the final test set.

AdLoop uses a shared Ad Card schema across agents. This design is
intentional because the schema defines the business-semantic space used
for supervision, diagnosis, and reconstruction. It also introduces a
potential schema-coupling risk: models may benefit partly from exposure to
the same field structure used to organize diagnostic items. We therefore
treat field-level diagnosis as a structured diagnostic proxy rather than a
causal attribution mechanism, and we report Card-quality evaluation and
benchmark quality-control procedures to assess the reliability of this
shared representation.

\subsection{Construction and Quality Control}
\label{app:benchmark_construction}

The Benchmark Agent iteratively generates, diagnoses, and revises
candidate items. Starting from an ad and its Ad Card, it
generates a question that tests the specific semantics of one identifiable
Card field. It then constructs plausible distractors, converts the item to
the common schema, and applies quality checks. Items are assigned one of
three states, \textbf{keep}, \textbf{revise}, or \textbf{remove}, and
revised items are screened again before inclusion.
Table~\ref{tab:benchmark_pipeline} summarizes the procedure.

\begin{table}[t]
\centering
{\footnotesize
\setlength{\tabcolsep}{4pt}
\renewcommand{\arraystretch}{1.12}
\hyphenpenalty=10000
\exhyphenpenalty=10000
\begin{tabularx}{\columnwidth}{
@{}
>{\RaggedRight\arraybackslash}p{0.27\columnwidth}
>{\RaggedRight\arraybackslash}X
@{}}
\toprule
\textbf{Stage} & \textbf{Operation and quality criterion} \\
\midrule

Candidate generation
&
Generate a question from the advertisement, business context, and frozen
Card. The question, answer, and primary field must be supported by the
available evidence. \\
\addlinespace[0.25em]

Distractor construction
&
Combine same-industry, surface-similar cross-industry, and semantic hard
negatives. Distractors must be plausible, distinguishable, and comparable
in specificity to the answer. \\
\addlinespace[0.25em]

Schema and isolation checks
&
Convert the item to the unified schema and verify its split and source
identifier. Training, feedback, and final advertisement instances must
remain disjoint. \\
\addlinespace[0.25em]

Quality diagnosis
&
Screen for ambiguity, field mismatch, leakage, option artifacts, and
position or length bias. Items with multiple defensible answers or
superficial shortcuts are revised or removed. \\
\addlinespace[0.25em]

Revision and freezing
&
Rewrite leaked descriptions, regenerate hard negatives, repair the schema,
and repeat screening. Retained items must require the advertisement to
resolve the intended distinction. \\
\bottomrule
\end{tabularx}
}
\vspace{-0.2cm}
\caption{Construction and quality-control pipeline for the feedback validation set and final test set. The same protocol is applied independently to the two disjoint ad pools.}
\label{tab:benchmark_pipeline}
\end{table}

We construct three types of distractors. Same-industry distractors
contrast comparable services with different business meanings.
Surface-similar distractors share wording, price expressions, or
advertising style but change the offer, audience, or intent. Semantic
hard negatives are fluent alternatives that encode an incorrect business
judgment. For example, audience questions distinguish the service user or
beneficiary from the actual decision maker, while fulfillment questions
distinguish an online consultation entry point from the subsequent service
path and its constraints.

Quality diagnosis covers recurring failure modes, including unsupported
or ambiguous answers, inconsistency between the item and its assigned
field, implausible or indistinguishable distractors, answerability from
the question and options alone, answer-position imbalance, and
option-length artifacts. Revised items undergo leakage analysis,
description rewriting, hard-negative regeneration, schema repair, and an
additional answerability check. Automated rules and model-based review are
followed by human spot checks for answer validity and ambiguity. After
this process, the final test set is frozen and removed from the feedback
procedure.

\subsection{Task--Field Organization}
\label{app:task_field}

The 12 tasks are summarized into four dimensions for reporting:
\textbf{Perception}, \textbf{Reasoning}, \textbf{Fulfillment \& Timing},
and \textbf{Risk}. These dimensions organize results but do not define the
feedback representation. Each question is annotated with single Card
field whose specific semantics it tests. Table~\ref{tab:task_field_mapping}
lists the task labels and commonly targeted Card fields.

\begin{table}[t]
\centering
{\footnotesize
\setlength{\tabcolsep}{4pt}
\renewcommand{\arraystretch}{1.15}
\begin{tabularx}{\columnwidth}{
@{}
>{\RaggedRight\arraybackslash}p{0.15\columnwidth}
>{\RaggedRight\arraybackslash}X
>{\RaggedRight\arraybackslash}p{0.25\columnwidth}
@{}}
\toprule
\textbf{Dimension} & \textbf{Tasks} & \textbf{Common fields} \\
\midrule

Perception
&
A1/A2: service classification; A4: target audience; B1: selling points
&
\texttt{offer}, \texttt{audience}, \texttt{persuasion} \\
\addlinespace[0.15em]

Reasoning
&
A3: user action; B2: benefits; C1: intent mapping
&
\texttt{persuasion}, \texttt{audience},
\texttt{intent\_mapping} \\
\addlinespace[0.15em]

Fulfillment \& Timing
&
C2: fulfillment; D1: timing; E3-A: fulfillment chain
&
\texttt{offer}, \texttt{intent\_mapping},
\texttt{timing}, \texttt{fulfillment} \\
\addlinespace[0.25em]

Risk
&
E3-B: risk level; E3-C: fulfillment friction
&
\texttt{timing}, \texttt{fulfillment} \\
\bottomrule
\end{tabularx}
}
\vspace{-0.1cm}
\caption{Task-to-Card-field mapping.}
\label{tab:task_field_mapping}
\vspace{-0.2cm}
\end{table}

The association between tasks and Card fields is deliberately
many-to-many at the benchmark level. Fulfillment can be tested by mode,
service-chain, or friction questions; audience can be tested by
target-user or decision-maker questions. Conversely, questions sharing the
same task label may target different Card fields. Each question is
constructed to isolate one identifiable primary field, which determines
both its reported field score and its diagnostic grouping. This
organization allows errors from different tasks to be aggregated into a
shared semantic weakness without treating task identity as a proxy for the
missing business semantics.

\subsection{Annotation and Human Validation}
\label{app:annotation_validation}

Each benchmark item records its task label, diagnostic Card field, correct
answer, error category, provenance, and quality-control status. The field
annotation determines score aggregation and field-level diagnostic
analysis. Candidate items are reviewed for evidential support, answer
uniqueness, and agreement between the intended reasoning and the assigned
Card field.

Because the Ad Card is shared by supervision construction and benchmark
annotation, we separately assess its reliability through the human
evaluation protocol.
Three annotators independently evaluated the same 300 Card instances. For
each of the six fields, an interpretation was labeled
\textbf{correct}, \textbf{partially correct}, or \textbf{incorrect},
receiving Soft Accuracy scores of $1$, $0.5$, and $0$, respectively.
Inter-annotator agreement is reported as Light's $\kappa$, the mean of
three pairwise Cohen's $\kappa$ coefficients computed from the original independent labels.

The evaluation yields an Overall Soft Accuracy of $81.6\%$ and a Light's
$\kappa$ of $0.614$. Agreement is similar across the six fields
($0.605$--$0.651$), while field-level accuracy varies more substantially.
In particular, \textit{fulfillment} obtains the lowest Soft Accuracy
($75.6\%$), indicating that service paths and operational constraints
remain the most difficult Card semantics to annotate. Field-level results
are reported in the main paper.

\subsection{Deduplication and Split Separation}
\label{app:dedup_split}

Raw advertisements are deduplicated before being assigned to training,
feedback, or final evaluation pools. Deduplication is performed using a
cascade of available creative identifiers, followed by a hash of
normalized advertisement text when identifiers are unavailable. An
advertisement is included only if its resolved deduplication key has not
appeared previously.

The training, feedback, and final pools are separated at the
advertisement-instance level. Benchmark items in the feedback validation
set and final test set are constructed from disjoint advertisement pools.
Training supervision examples are deduplicated within each feedback
round. Cross-round reuse of the same source Card is allowed only when it
is converted into different supervision types or reweighted according to
updated field-level diagnostics.

\section{Feedback-loop and Training Details}
\label{app:feedback_loop_details}

\subsection{Training Configuration}
\label{app:training_config}

Full-parameter post-training uses
\textbf{adamw} with an initial learning rate of
$1.5\times10^{-5}$, a cosine learning-rate schedule, a warmup ratio of
$0.05$, zero weight decay, and a maximum gradient norm of $1.0$.
We train for three epochs with a batch size of $96$ and a maximum
sequence length of $1{,}024$. Training uses BF16 precision with TF32
enabled and NEFTune with $\alpha=5.0$.
All post-training runs use random seed $42$, and the task-balancing
coefficient is set to $\alpha_{\mathrm{task}}=0.5$.

\subsection{Feedback-loop Configuration and Model Selection}
\label{app:feedback_loop_config}

The final reconstructed training set contains $N=360{,}000$ examples. These examples are constructed from quality-filtered
Ad Cards and are divided into three supervision types: attribute
supervision, reasoning supervision, and contrastive supervision. Unless
otherwise stated, the target model is initialized from the same frozen
base checkpoint $\theta_0$ at each round and trained under the same
training schedule.

The feedback loop runs for at most $T=5$ rounds. At round $t$, the model
is trained on the reconstructed supervision set $D_t^{\mathrm{train}}$
and evaluated on the feedback validation set
$\mathcal{B}_{\mathrm{feedback}}$. The selection statistic is the overall
exact-match accuracy:
\begin{equation}
S_t =
\frac{1}{|\mathcal{B}_{\mathrm{feedback}}|}
\sum_{j \in \mathcal{B}_{\mathrm{feedback}}}
\mathbb{I}[\hat{y}^{(t)}_j = y_j].
\label{eq:feedback_selection_stat}
\end{equation}
Training stops when the feedback statistic fails to improve for two
consecutive rounds, or when the maximum number of rounds is reached. The
final adapted model $\theta^\ast$ is selected by the best feedback-set
statistic $S_t$. Neither model selection nor stopping uses the final test
set.

\subsection{Supervision Types}
\label{app:supervision_types}

The training pool contains three types of field-aligned supervision.
Attribute supervision targets explicit properties of a Card field, such
as the advertised service category or offer type. Reasoning supervision
targets implicit business semantics, such as the actual decision maker,
the intended user intent, or potential fulfillment risks. Contrastive
supervision compares advertisements with similar surface forms but
different business meanings, encouraging the model to distinguish
semantic differences that are not obvious from lexical overlap alone.

In our experiments, the full training pool contains approximately
$360{,}000$ examples, with an attribute:reasoning:contrastive ratio of
0.4 :0.4 :0.2. This corresponds to approximately $144{,}000$ attribute
examples, $144{,}000$ reasoning examples, and $72{,}000$ contrastive
examples. The allocation across the six Card fields is recomputed after
each feedback round according to the field-level diagnostic report, while
the total training budget remains fixed.

\subsection{Matched Ablation Protocol}
\label{app:matched_ablation}

All ablation settings are evaluated under the same target model, base
checkpoint, training-set size, training schedule, checkpoint-selection
protocol, feedback validation set, and final test set. They differ only
in the feedback granularity or training objective being ablated. In the
open-loop setting, training data are generated once and are not
reconstructed from feedback diagnostics. In the task-level feedback
setting, errors are aggregated by task category. In the field-level
feedback setting, errors are aggregated by the primary Ad Card field
associated with each question. For the CCL ablation, the training data
and selection protocol are held fixed, and only the use of Ad Card based
output-side intermediate supervision is changed.
